\documentclass[twocolumn,superscriptaddress]{revtex4}
\usepackage[colorlinks=true,linkcolor=blue, citecolor=blue,urlcolor=blue]{hyperref}
\usepackage{graphicx}
\usepackage{subfigure}
\usepackage{dcolumn}
\usepackage{amsmath}

\begin{document}

\title{Identified-hadron directed flow in Au+Au collisions at $\sqrt{s_{NN}}=27$ GeV from updated AMPT calculations}

\author{Lin-Jian Li}
\affiliation{School of Physics, Faculty of Basic Sciences, University of Shanghai for Science and Technology, Shanghai 200093, China}
\author{Peng Tian}
\affiliation{School of Physics, Faculty of Basic Sciences, University of Shanghai for Science and Technology, Shanghai 200093, China}
\author{Xin-Li Zhao}
\email{zhaoxinli@usst.edu.cn}
\affiliation{School of Physics, Faculty of Basic Sciences, University of Shanghai for Science and Technology, Shanghai 200093, China}

\begin{abstract}
We study identified-hadron directed flow $v_1$ in Au+Au collisions at $\sqrt{s_{NN}}=27$ GeV using the latest version of A Multi-Phase Transport (AMPT) model and AMPT with new coalescence. Both calculations use the same new quark coalescence prescription, while updated AMPT further includes updated initial-state nuclear ingredients and local nuclear scaling. The stage-by-stage analysis shows that the partonic $v_1$ is small, whereas a sizable hadronic $v_1$ develops after coalescence and is partially reduced by hadronic rescattering. Compared with STAR data, AMPT with new coalescence gives a better description of the pion and kaon slopes, while both calculations overpredict the baryon--antibaryon splitting for $p$, $\bar{p}$, $\Lambda$, and $\bar{\Lambda}$. These results indicate that identified-hadron $v_1$, especially net-baryon flow and particle--antiparticle splitting, provides a stringent constraint on baryon transport and finite-baryon-density dynamics in AMPT.
\end{abstract}

\maketitle

\section{Introduction}
\label{sec:introduction}

Relativistic heavy-ion collisions provide a unique opportunity to study strongly interacting matter governed by Quantum Chromodynamics (QCD) over a wide range of temperature and baryon chemical potential. The Beam Energy Scan (BES) program at the Relativistic Heavy Ion Collider (RHIC) is designed to explore the finite-baryon-density region of the QCD phase diagram, where baryon stopping, longitudinal dynamics, and the equation of state of the produced matter play essential roles~\cite{STAR:2010vob,Bzdak:2019pkr,STAR:2017sal,chen2024properties,Chen:2024aom} Au+Au collisions at $\sqrt{s_{NN}}=27$ GeV lie in an intermediate-energy region in which both partonic collectivity and a sizable transported-baryon component may influence final-state observables. This energy therefore provides an important testing ground for microscopic transport models that aim to describe the transition from early partonic dynamics to hadronic freeze-out.

Recent studies have also emphasized that flow observables can retain sensitivity to details of the initial nuclear structure, such as nuclear deformation and neutron-skin effects~\cite{Li:2025hae,Ma:2026voz,ChunJian:2024vdk,Zhao:2026xdb,Zhang:2025zrm,Zhao:2024feh}. This provides additional motivation for testing updated initial-state ingredients in transport models with observables that are sensitive to the early collision dynamics, such as directed flow. Anisotropic flow is one of the most important observables for characterizing the collective dynamics of heavy-ion collisions. The azimuthal distribution of final-state particles can be expanded in Fourier coefficients $v_n$ with respect to a reference plane $\Psi_n$, where the first harmonic coefficient $v_1$ is known as directed flow~\cite{Ollitrault:1992bk,Voloshin:1994mz,Poskanzer:1998yz}. Directed flow describes the sideward collective motion of produced particles relative to the reference plane. In symmetric nucleus-nucleus collisions, the rapidity-odd component of $v_1(y)$ is sensitive to the early space-time asymmetry, longitudinal momentum deposition, spectator geometry, and baryon transport~\cite{Sorge:1996pc,Brachmann:1999xt,Csernai:1999nf,Bozek:2010bi,Du:2022yok,Parida:2022ppj,Jiang:2023fad}. Its midrapidity slope, $\left. dv_1/dy \right|_{y=0}$, has been widely used as a compact measure of the directed-flow signal. In the BES energy region, this slope provides a stringent constraint on the early pressure gradients and the dynamical evolution of matter at finite net-baryon density~\cite{zhong2026fluid}.

The species dependence of $v_1$ carries additional information on the microscopic origin of the collective motion. Pions mainly reflect the response of produced light-quark matter, whereas kaons are sensitive to strangeness production and strange-quark transport. Protons and antiprotons probe the interplay between transported baryon number and pair-produced baryon-antibaryon components~\cite{Guo:2012qi}. Hyperons such as $\Lambda$ and $\bar{\Lambda}$ further connect baryon transport with strangeness dynamics~\cite{Nara:2022kbb}. At $\sqrt{s_{NN}}=27$ GeV, where the transported-baryon contribution near midrapidity is more pronounced than at top RHIC energy, particle-antiparticle differences and constructed net-particle observables are particularly important. 
The Solenoidal Tracker at RHIC (STAR) Collaboration has reported systematic measurements of identified-particle $v_1$ in Au+Au collisions over the BES energy range, including $\pi$, $K$, $p$, and $\Lambda$  \cite{STAR:2014clz,STAR:2017okv,STAR:2019bjj}. These measurements provide a stringent benchmark for transport models because the model must simultaneously describe the sign and magnitude of $v_1(y)$, its midrapidity slope, the hadron-species dependence, and the particle-antiparticle splitting. Such a comparison is especially demanding at $\sqrt{s_{NN}}=27$ GeV, where produced matter, transported baryon number, partonic interactions, coalescence, and hadronic rescattering can all contribute to the final directed-flow pattern.

A Multi-Phase Transport (AMPT) model is a microscopic transport framework that describes heavy-ion collisions through initial particle production, partonic scatterings, quark coalescence, and hadronic rescattering \cite{Lin:2004en}. Its multi-stage structure makes it well suited for studying the generation and modification of $v_1$ from the partonic stage to the final hadronic state. In this work, we compare the updated AMPT \cite{Lin:2021mdn} with the AMPT with new coalescence \cite{He:2017tla}. The two calculations employ the same new quark coalescence prescription but differ in several initial-state and bulk-evolution ingredients implemented in AMPT. This setup allows us to examine the influence of these updated ingredients on identified-hadron directed flow while keeping the hadronization algorithm fixed. Therefore, differences between the two calculations should be interpreted as the combined effect of the updated AMPT ingredients rather than as a consequence of changing the coalescence prescription itself.

The central goal of this work is to determine whether the updated initial-state nuclear ingredients and local nuclear scaling in the updated AMPT improve the description of species-dependent $v_1$ and particle-antiparticle splitting in Au+Au collisions at $\sqrt{s_{NN}}=27$ GeV. The novelty of the present study is the combined use of event-plane validation, stage-by-stage AMPT evolution, identified-hadron systematics, net-particle $v_1$, and midrapidity slope observables to assess the dynamical origin of the model differences. We first examine the sensitivity of $v_1$ to different event-plane reconstruction methods and then follow the development of $v_1$ through different stages of the collision evolution. For final-state identified hadrons, we use a fixed spectator-plane (SP) reconstruction and compare the rapidity dependence of $v_1$ for $\pi^+$, $\pi^-$, $K^+$, $K^-$, $K_S^0$, $p$, $\bar{p}$, $\Lambda$, $\bar{\Lambda}$, net protons, and net $\Lambda$'s with STAR measurements. We further extract $dv_1/dy$ and $\Delta (dv_1/dy)$ at midrapidity to quantify the model performance across different hadron species. 

The paper is organized as follows. Section~\ref{sec:model} describes the model setup and analysis method. Section~\ref{sec:results} presents the results and discussion. Section~\ref{sec:summary} summarizes the main conclusions.

\section{Model and analysis method}
\label{sec:model}

The AMPT model contains four main components: initial conditions from the Heavy-Ion Jet Interaction Generator (HIJING), partonic scatterings described by Zhang's Parton Cascade (ZPC), hadronization through quark coalescence, and hadronic rescatterings via A Relativistic Transport (ART) model~\cite{Lin:2004en,Lin:2001zk}. In the string-melting mode, excited strings are converted into valence quarks and antiquarks, which subsequently interact through elastic parton scatterings before hadronization. This framework allows us to trace the generation and evolution of $v_1$ from the partonic stage to the final hadronic state. In this work, Au+Au collisions at $\sqrt{s_{NN}}=27$ GeV are simulated with the string-melting mode for the 10--40\% centrality.

Two string-melting AMPT calculations are used in this work. The first one is the updated AMPT version, ampt-v1.51-v2.51~\cite{ampt26}. In addition to the new quark coalescence model, this version incorporates modern parton distribution functions (PDFs) for a free proton, modern position-dependent nuclear shadowing for heavy nuclei, corrected heavy-quark production, and a local nuclear scaling of selected key parameters that improves the description of the centrality or system-size dependence of $\langle p_T\rangle$~\cite{Lin:2021mdn,Zhang:2019utb,Zhang:2021vvp,Zhang:2022fum}. The second calculation is AMPT with new coalescence, which includes the same new quark coalescence prescription but does not contain the additional updates listed above~\cite{He:2017tla}. All common parameters and analysis settings are kept the same in the two calculations unless explicitly stated. The corrected heavy-quark production is part of the updated AMPT version, but it is not expected to be a dominant source of differences for the light-flavor hadrons analyzed in this work. This controlled comparison is used to assess the combined influence of the updated initial-state nuclear ingredients and local nuclear scaling in AMPT on the directed-flow observables.

The first-order harmonic coefficient is calculated as $v_1\{\Psi\}=\left\langle \cos(\phi-\Psi) \right\rangle,$
where $\phi$ is the azimuthal angle of the particle momentum, $\Psi$ is the reference plane and $\left\langle ... \right\rangle$ denotes an average over particles and events. 
Several reference planes are examined in this work, including an EPD-like event plane $\Psi_{\rm EPD}$~\cite{STAR:2024ujm}, the reaction plane $\Psi_{\rm RP}$, the participant plane $\Psi_{\rm PP}$~\cite{Chen:2023jhx,Chen:2025jmb,Alver:2010gr}, and the spectator plane $\Psi_{\rm SP}$~\cite{Chen:2023jhx,Chen:2025jmb,ALICE:2013xri}.
In AMPT, the reaction plane is fixed by the impact-parameter direction and is taken as $\Psi_{\rm RP}=0$~\cite{Jiang:2016woz}. 

$\Psi_{\rm EPD}$ is reconstructed from final-state particles in the pseudorapidity range $2.1<|\eta|<5.1$ as~\cite{Voloshin:2008dg,Poskanzer:1998yz}
\begin{equation}
\begin{split}
\Psi_{\rm EPD}^{a}&=\operatorname{atan2}\left(Q_{1,y}^{a},Q_{1,x}^{a}\right), \\
Q_{1,x}^{a}&=\sum_{i\in a} w_i\cos\phi_i, \qquad Q_{1,y}^{a}=\sum_{i\in a} w_i\sin\phi_i,
\label{eq:epd_plane}
\end{split}
\end{equation}
where $a$ denotes the west or east EPD-like subevent, $\phi_i$ is the azimuthal angle of the $i$th particle, and $w_i$ is taken to be the particle energy to mimic the STAR EPD analysis~\cite{STAR:2024ujm,Adams:2019fpo}. The west subevent is constructed from particles in $2.1<\eta<5.1$, while the east subevent is constructed from particles in $-5.1<\eta<-2.1$. A shift of $\pi$ is applied to $\Psi_{\rm EPD}^{\rm E}$ so that the first-order plane direction follows the same convention as that of $\Psi_{\rm EPD}^{\rm W}$.

$\Psi_{\rm PP}$ is reconstructed from the initial parton distribution in coordinate space and defined as~\cite{Chen:2023jhx,Chen:2025jmb,Alver:2010gr}
\begin{equation}
\Psi_{\rm PP}=\operatorname{atan2}\left(\left\langle r_p\sin\phi_p \right\rangle,\left\langle r_p\cos\phi_p \right\rangle\right),
\label{eq:pp_plane}
\end{equation}
where $r_p$ and $\phi_p$ are the transverse displacement and azimuthal angle of the $p$th initial parton relative to the transverse center of mass of all participating partons.

$\Psi_{\rm SP}$ is reconstructed from the spectator neutrons in coordinate space and defined as~\cite{Chen:2023jhx,Chen:2025jmb,ALICE:2013xri}
\begin{equation}
\Psi_{\rm SP}=\operatorname{atan2}\left(\left\langle r_s\sin\phi_s \right\rangle,\left\langle r_s\cos\phi_s \right\rangle_b\right),
\label{eq:sp_plane}
\end{equation}
where $r_s$ and $\phi_s$ are the transverse displacement and azimuthal angle of the $s$th spectator neutron relative to the transverse center of mass of all spectator neutrons.

The identified-particle kinematic selections follow the corresponding STAR measurements. For $\pi^\pm$ and $K^\pm$, we use $0.2<p_T<1.6$ GeV/c~\cite{STAR:2014clz}. For $p$ and $\bar{p}$, we use $0.4<p_T<2.0$ GeV/$c$~\cite{STAR:2014clz}. For $K_S^0$, $\Lambda$, and $\bar{\Lambda}$, we use $0.2<p_T<5.0$ GeV/$c$~\cite{STAR:2017okv}. The charged-hadron results used in the reference-plane and stage-dependence studies are $0.15<p_T<2.0$ GeV/$c$.

For net-baryon $v_1$, we use the standard decomposition
\begin{equation}
\begin{split}
v_1^{\rm net\text{-}B}(y)&=\frac{v_1^{B}(y)-r_B(y)v_1^{\bar B}(y)}{1-r_B(y)},\\ 
\qquad r_B(y)&=\frac{N_{\bar B}(y)}{N_B(y)},
\end{split}
\label{eq:netbaryon}
\end{equation}
where $B$ denotes either $p$ or $\Lambda$. The ratio $r_B$ is evaluated in the same rapidity interval and with the same kinematic selection as the corresponding $v_1$ measurement.

\section{Results and discussion}
\label{sec:results}

\begin{figure*}[htb]
  \begin{minipage}[t]{0.75\linewidth}
    \centering
    \includegraphics[width=0.9\textwidth]{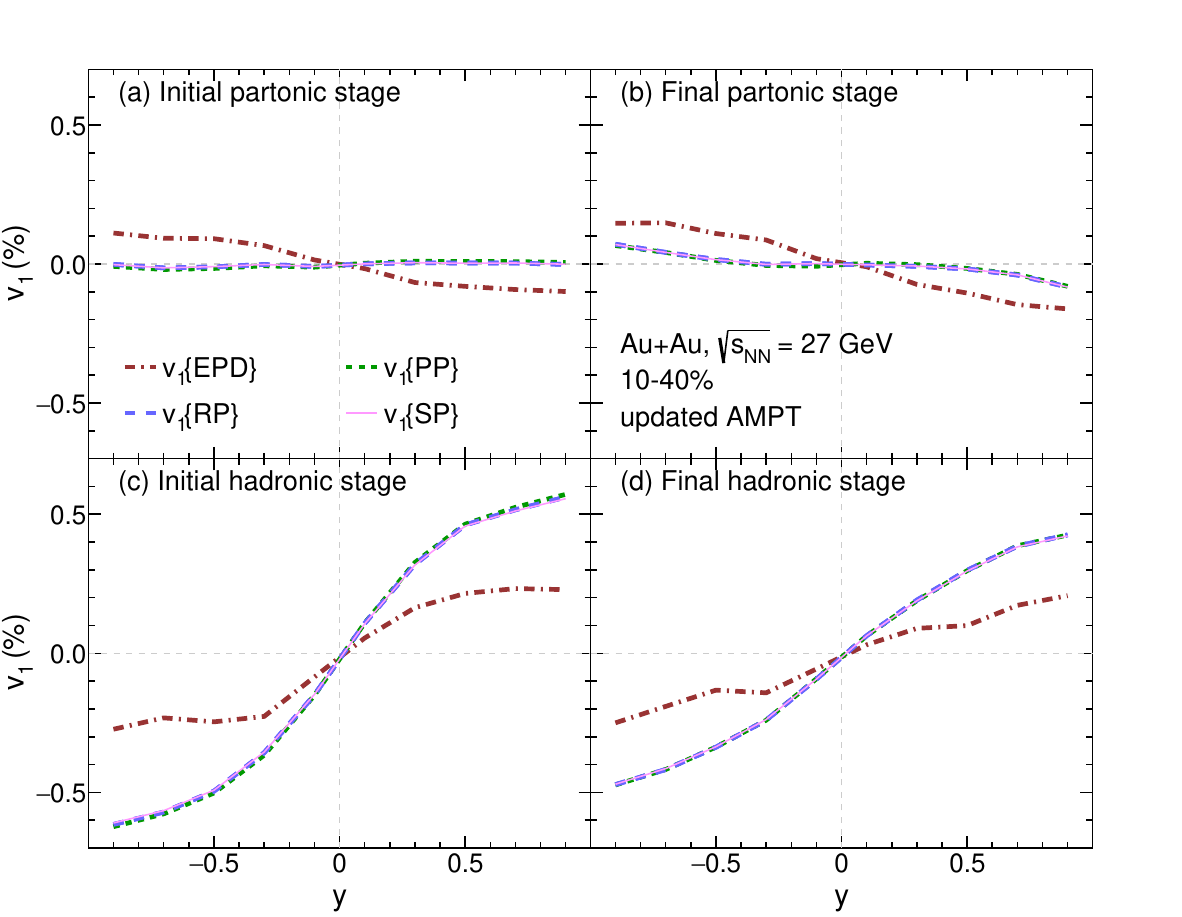}
  \end{minipage}
  \caption{$v_1(y)$ for charged particles in 10--40\% central Au+Au collisions at $\sqrt{s_{NN}}=27$ GeV calculated with the updated AMPT using different reference-plane methods at different evolution stages: (a) the initial partonic stage, (b) the final partonic stage, (c) the initial hadronic stage, and (d) the final hadronic stage.}
\label{fig:1}
\end{figure*}

\begin{figure*}[htb]
  \begin{minipage}[t]{0.45\linewidth}
    \centering
    \includegraphics[width=0.9\textwidth]{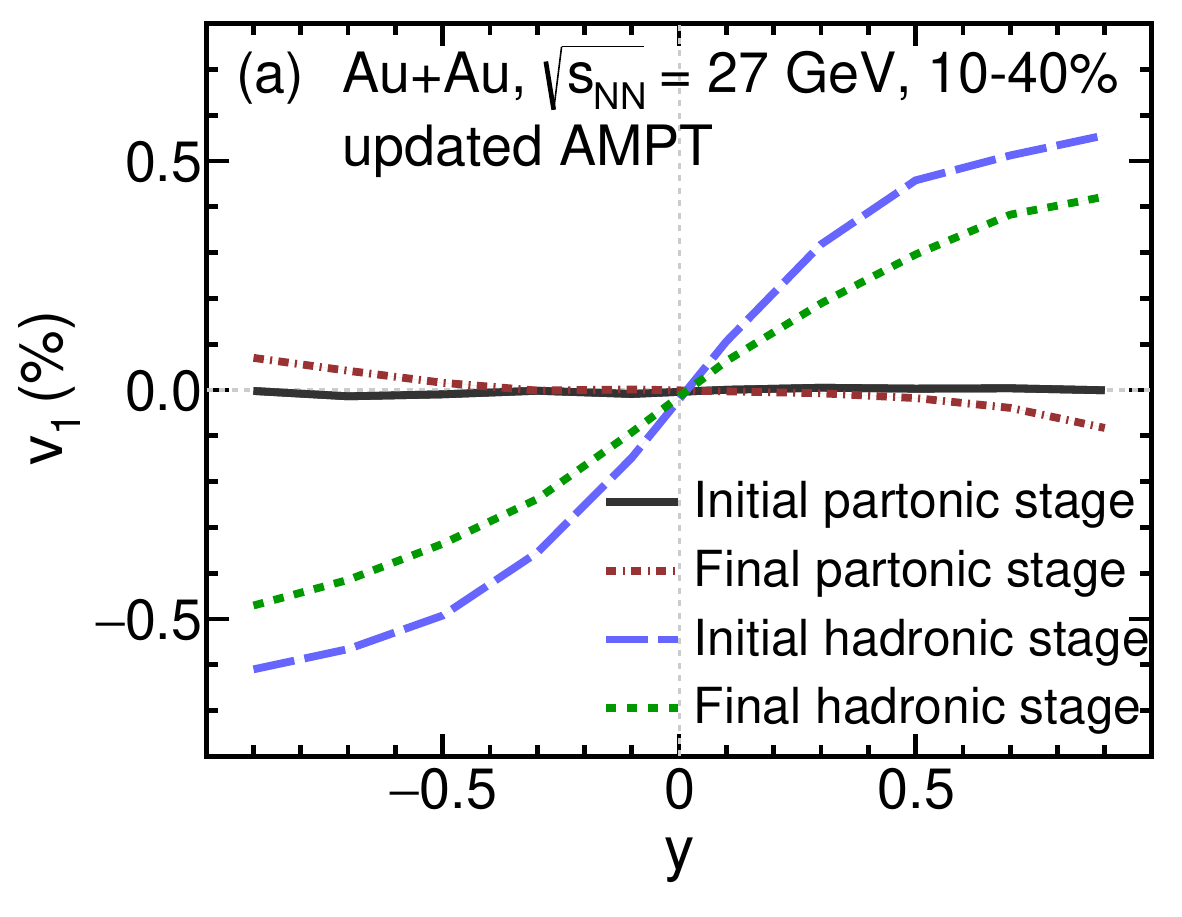}
  \end{minipage}%
     \begin{minipage}[t]{0.45\linewidth}
    \centering
    \includegraphics[width=0.9\textwidth]{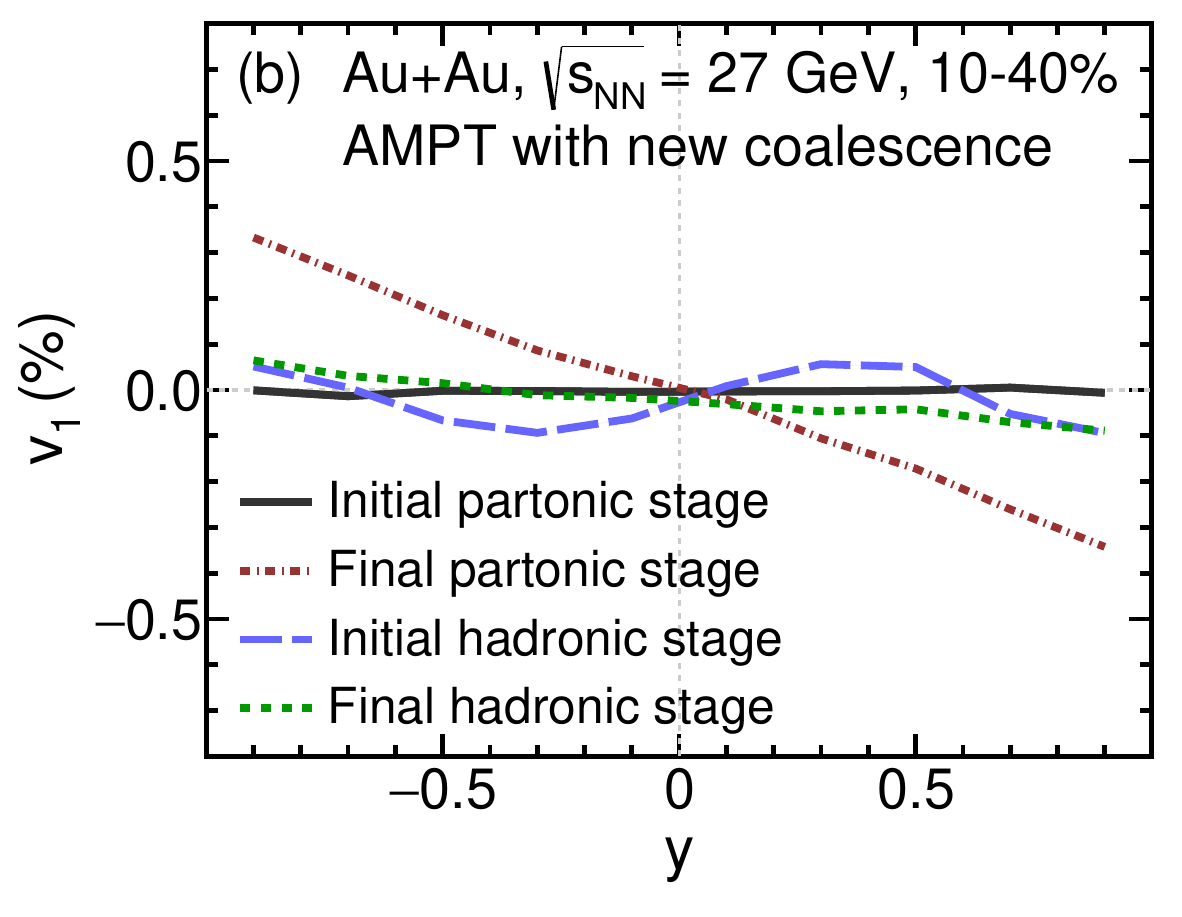}
  \end{minipage}
  \caption{$v_1(y)$ for charged hadrons in 10--40\% central Au+Au collisions at $\sqrt{s_{NN}}=27$ GeV obtained using the spectator-plane method at four different evolution stages in (a) the updated AMPT and (b) AMPT with the new coalescence.}
\label{fig:2}
\end{figure*}

\begin{figure*}[htb]
  \begin{minipage}[t]{0.45\linewidth}
    \centering
    \includegraphics[width=0.9\textwidth]{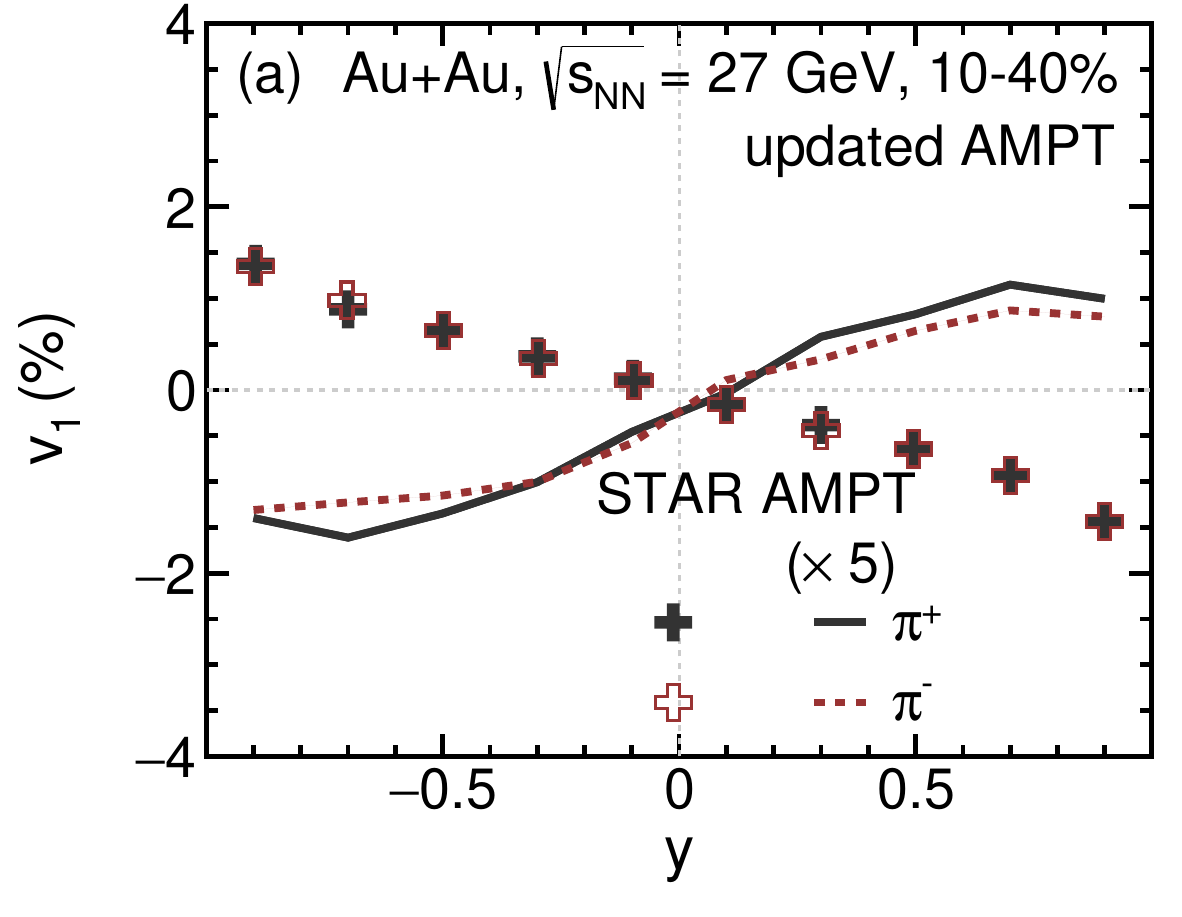}
  \end{minipage}%
     \begin{minipage}[t]{0.45\linewidth}
    \centering
    \includegraphics[width=0.9\textwidth]{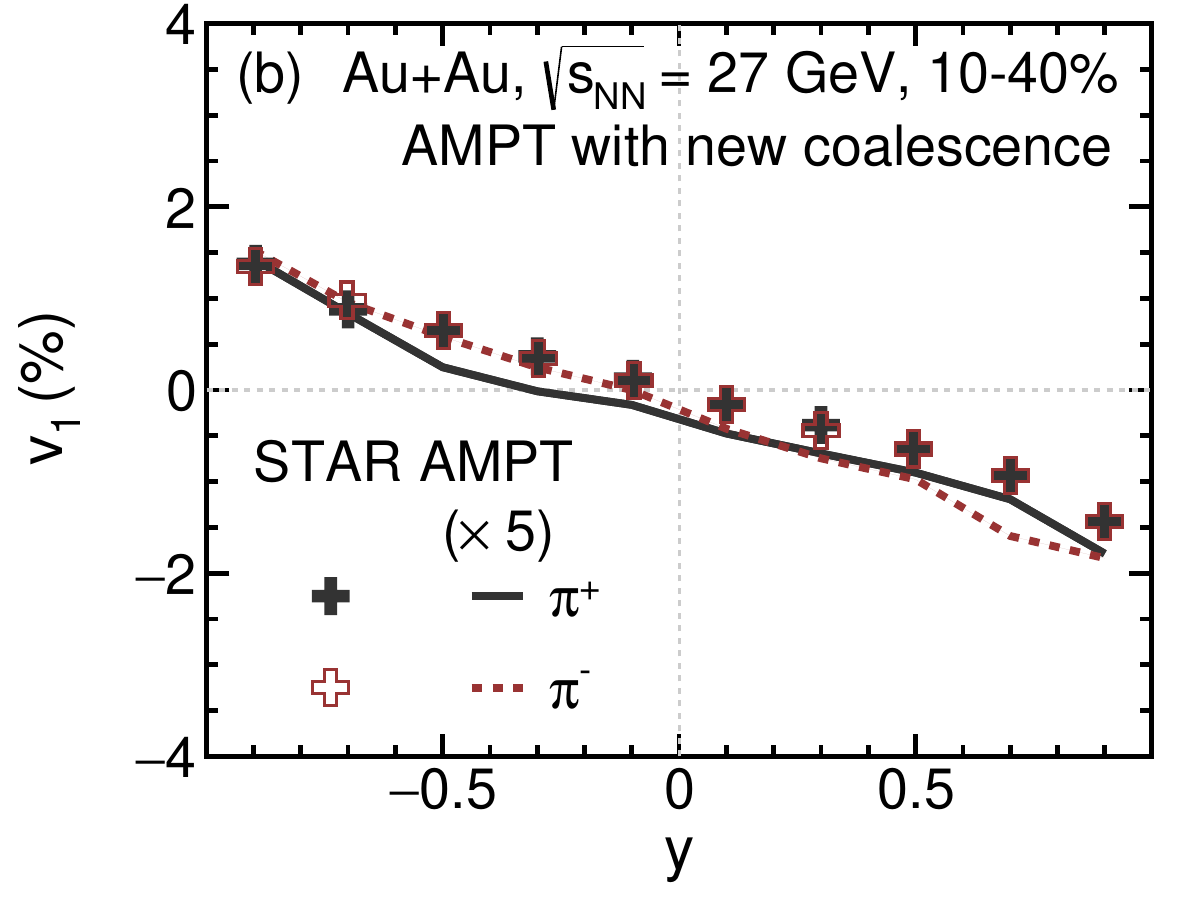}
  \end{minipage}
  \caption{$v_1(y)$ for $\pi^{+}$ and $\pi^{-}$ in 10--40\% central Au+Au collisions at $\sqrt{s_{NN}}=27$ GeV obtained using the spectator-plane method and compared with STAR data in (a) the updated AMPT and (b) AMPT with the new coalescence.}
\label{fig:3}
\end{figure*}

\begin{figure*}[htb]
  \begin{minipage}[t]{0.45\linewidth}
    \centering
    \includegraphics[width=0.9\textwidth]{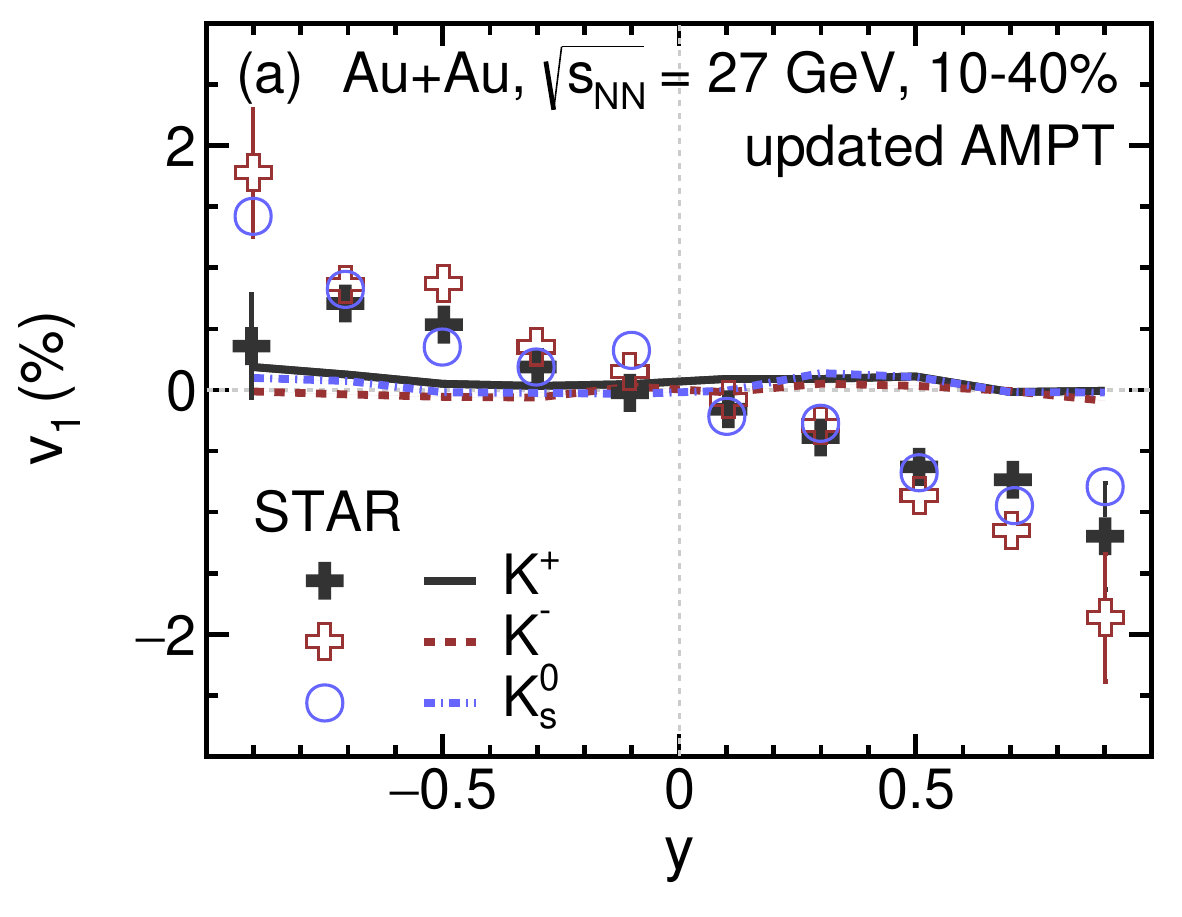}
  \end{minipage}%
     \begin{minipage}[t]{0.45\linewidth}
    \centering
    \includegraphics[width=0.9\textwidth]{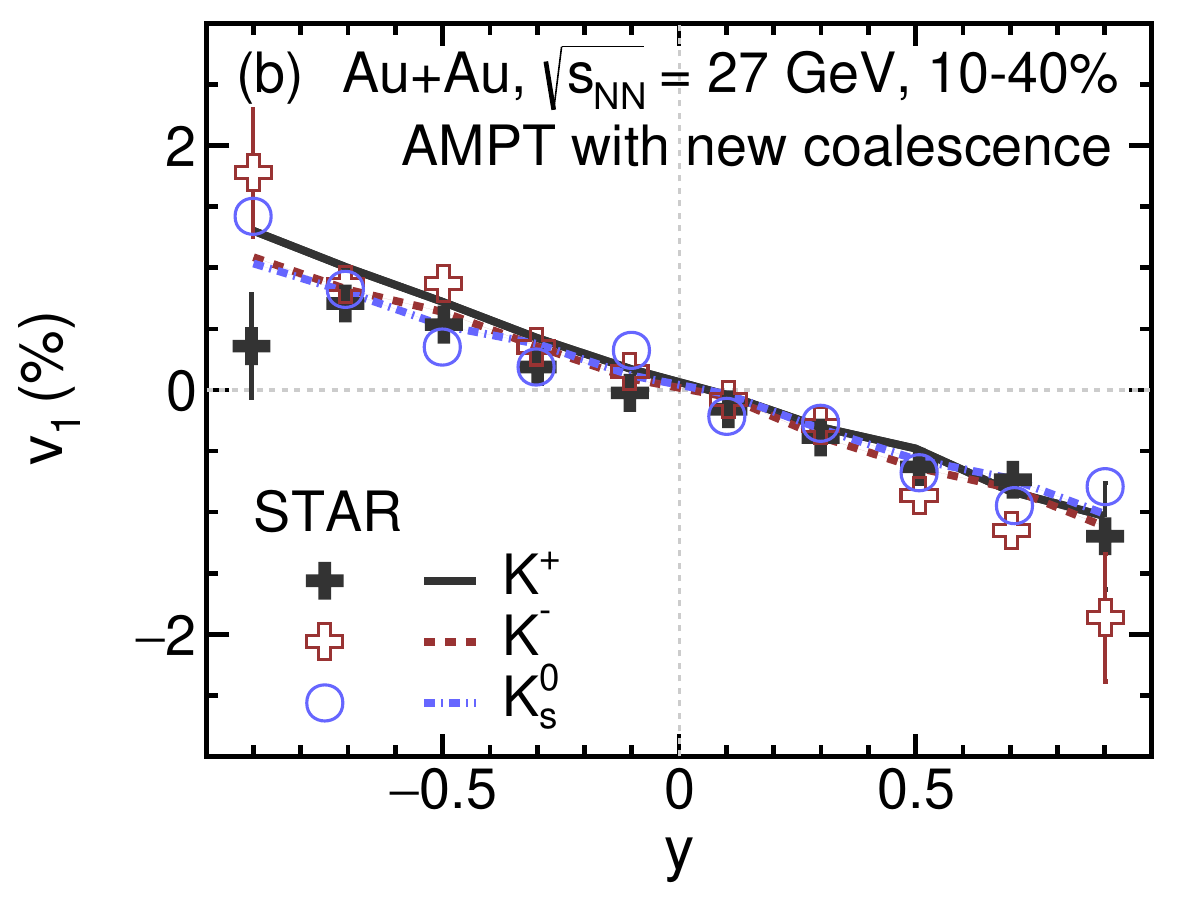}
  \end{minipage}
    \caption{$v_1(y)$ for  $K^+$, $K^-$, and $K_S^0$ in 10--40\% central Au+Au collisions at $\sqrt{s_{NN}}=27$ GeV obtained using the spectator-plane method and compared with STAR data in (a) the updated AMPT and (b) AMPT with the new coalescence.}
\label{fig:4}
\end{figure*}

\begin{figure*}[htb]
  \begin{minipage}[t]{0.45\linewidth}
    \centering
    \includegraphics[width=0.9\textwidth]{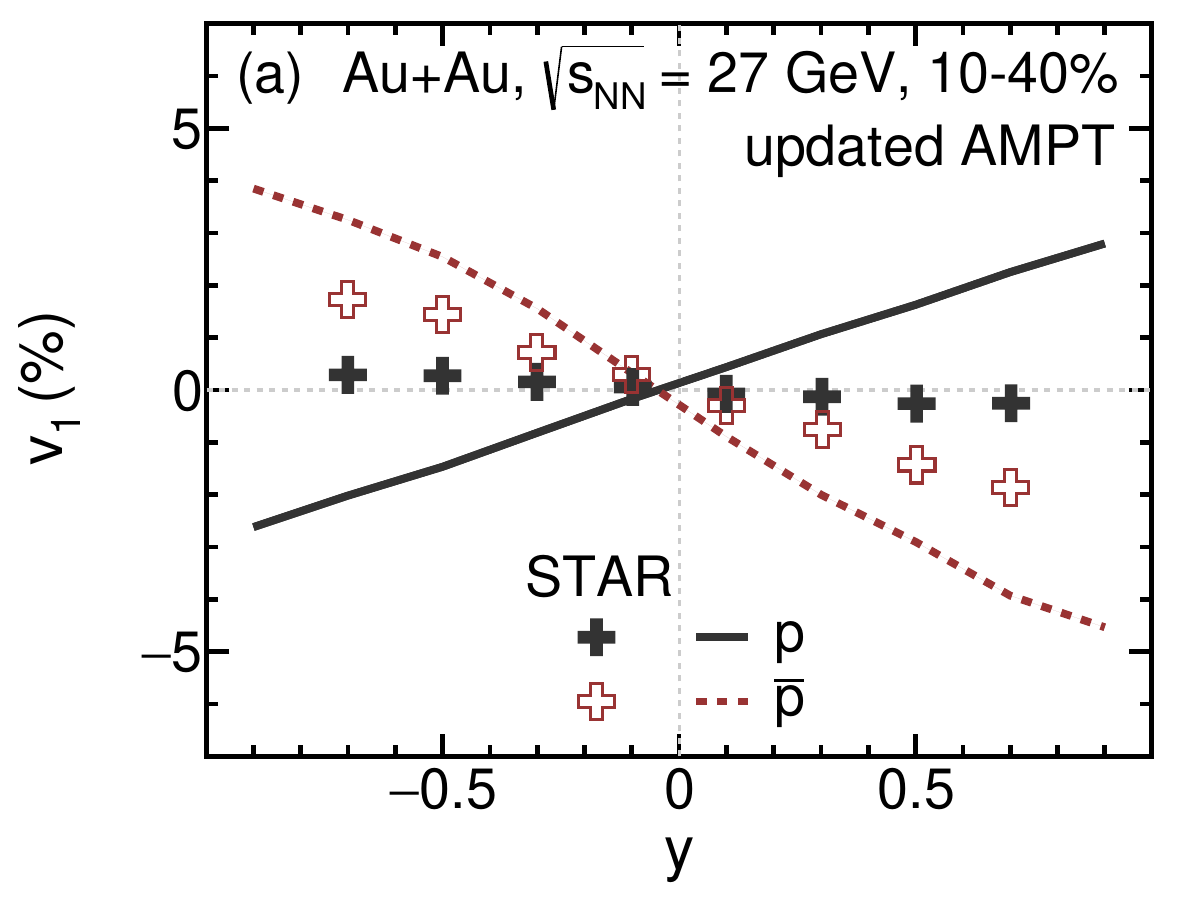}
  \end{minipage}%
     \begin{minipage}[t]{0.45\linewidth}
    \centering
    \includegraphics[width=0.9\textwidth]{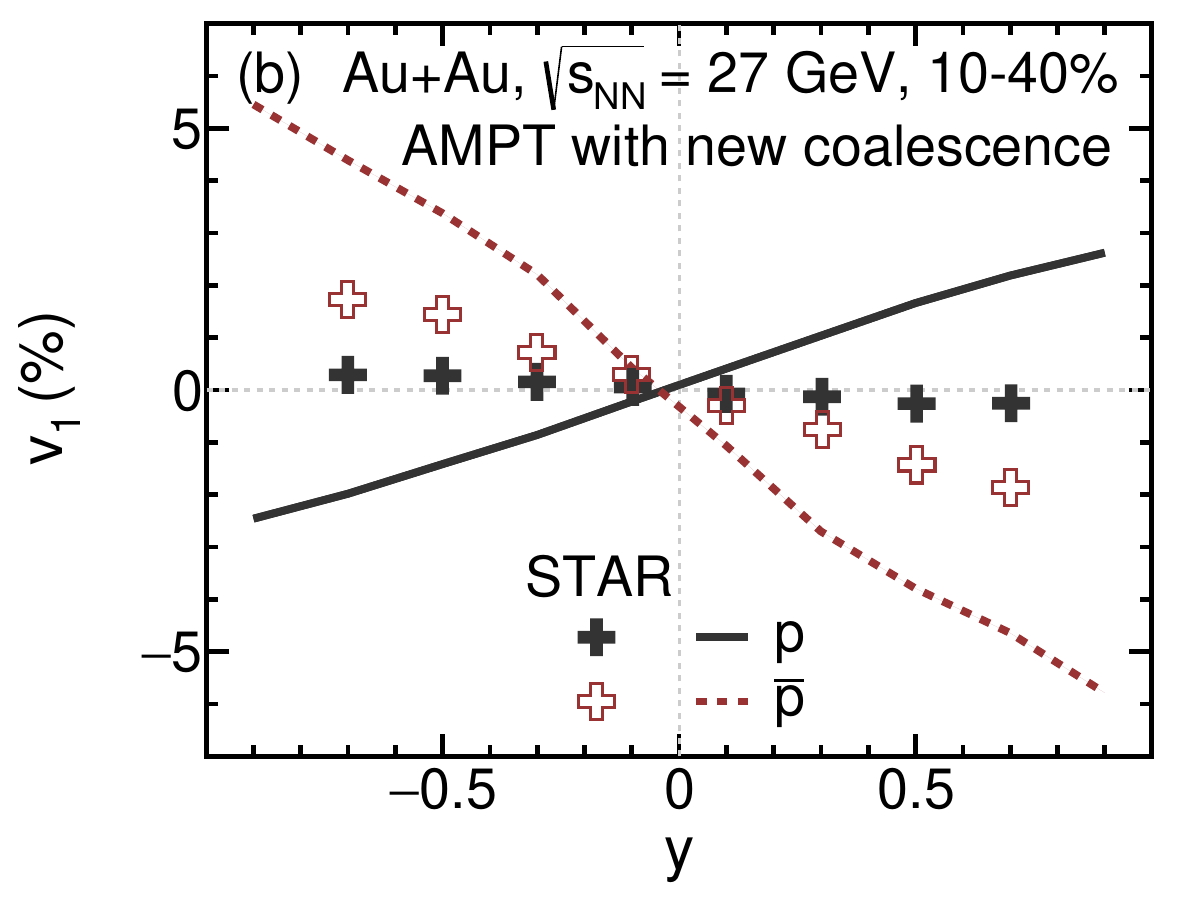}
  \end{minipage}
  \caption{$v_1(y)$ for $p$ and $\bar{p}$ in 10--40\% central Au+Au collisions at $\sqrt{s_{NN}}=27$ GeV obtained using the spectator-plane method and compared with STAR data in (a) the updated AMPT and (b) AMPT with the new coalescence.}
\label{fig:5}
\end{figure*}

\begin{figure*}[htb]
  \begin{minipage}[t]{0.45\linewidth}
    \centering
    \includegraphics[width=0.9\textwidth]{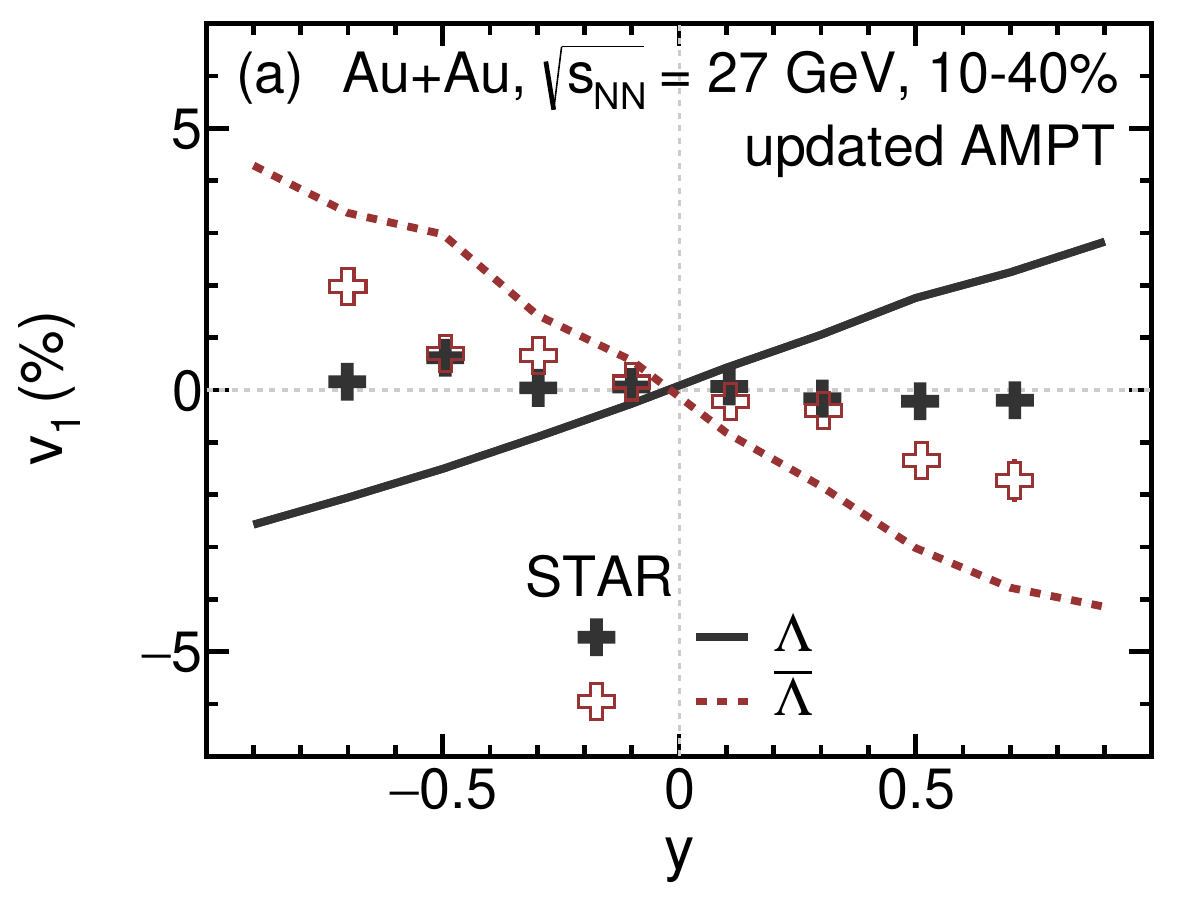}
  \end{minipage}%
     \begin{minipage}[t]{0.45\linewidth}
    \centering
    \includegraphics[width=0.9\textwidth]{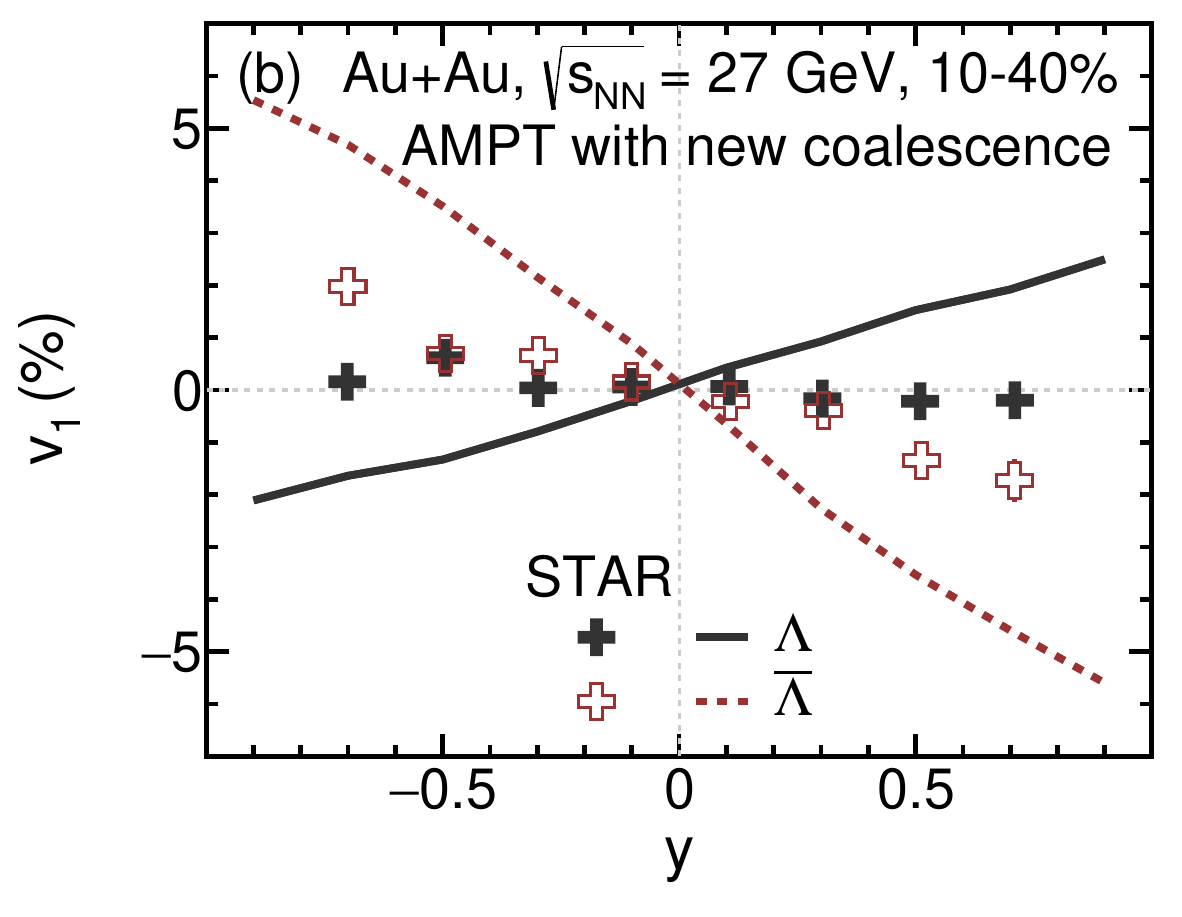}
  \end{minipage}
  \caption{$v_1(y)$ for $\Lambda$ and $\bar{\Lambda}$ in 10--40\% central Au+Au collisions at $\sqrt{s_{NN}}=27$ GeV obtained using the spectator-plane method and compared with STAR data in (a) the updated AMPT and (b) AMPT with the new coalescence.}
\label{fig:6}
\end{figure*}

\begin{figure*}[htb]
  \begin{minipage}[t]{0.45\linewidth}
    \centering
    \includegraphics[width=0.9\textwidth]{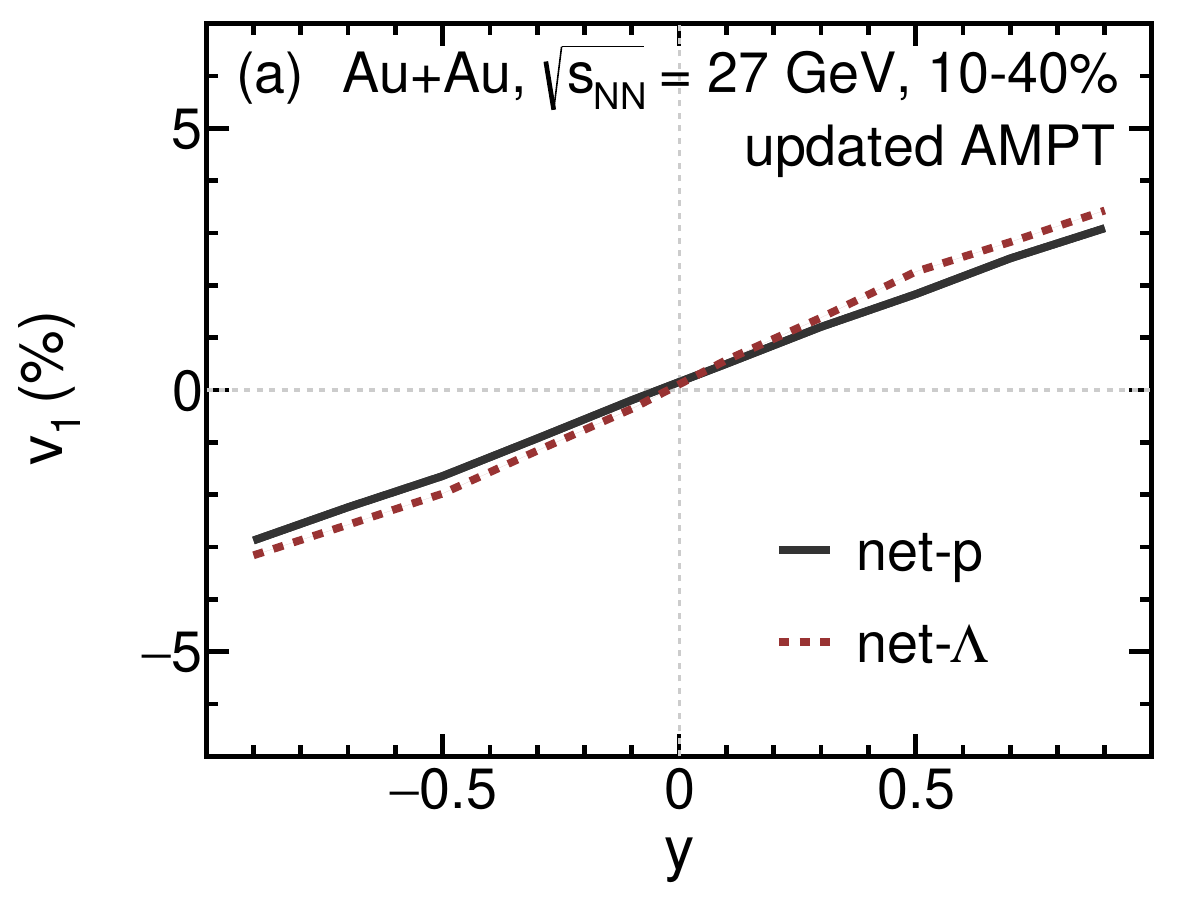}
  \end{minipage}%
     \begin{minipage}[t]{0.45\linewidth}
    \centering
    \includegraphics[width=0.9\textwidth]{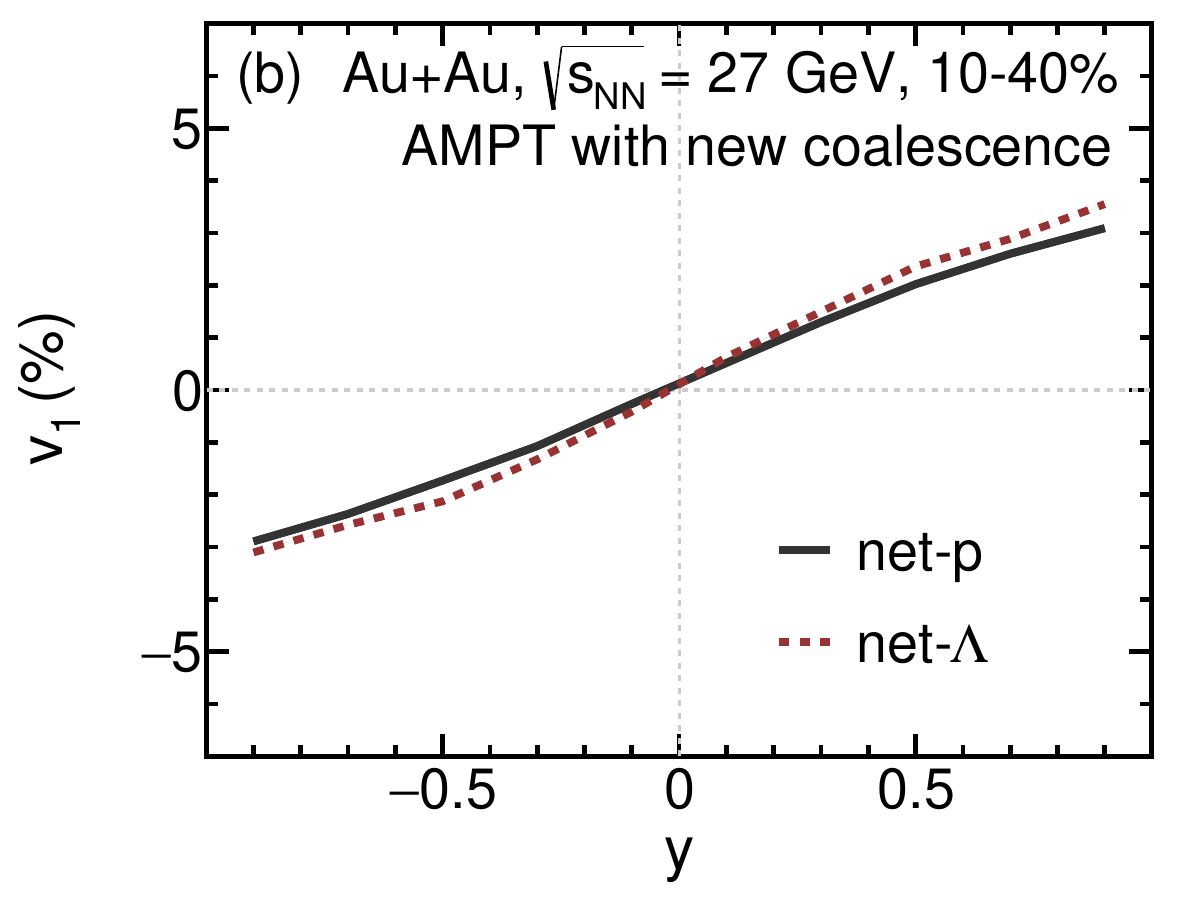}
  \end{minipage}
  \caption{$v_1(y)$ for net $p$ and net $\Lambda$ in 10--40\% central Au+Au collisions at $\sqrt{s_{NN}}=27$ GeV obtained using the spectator-plane method in (a) the updated AMPT and (b) AMPT with the new coalescence.}
\label{fig:7}
\end{figure*}

\begin{figure*}[htb]
  \begin{minipage}[t]{0.45\linewidth}
    \centering
    \includegraphics[width=0.9\textwidth]{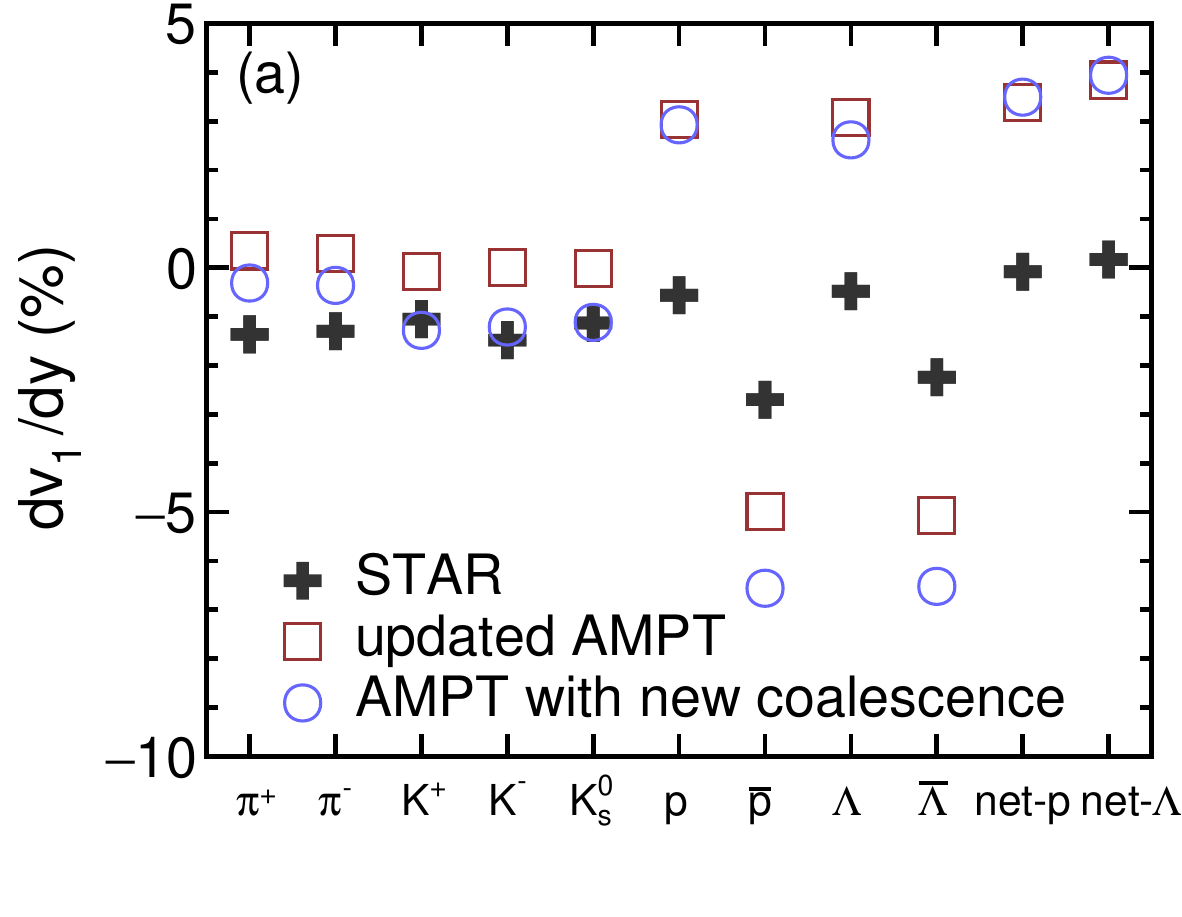}
  \end{minipage}%
     \begin{minipage}[t]{0.45\linewidth}
    \centering
    \includegraphics[width=0.9\textwidth]{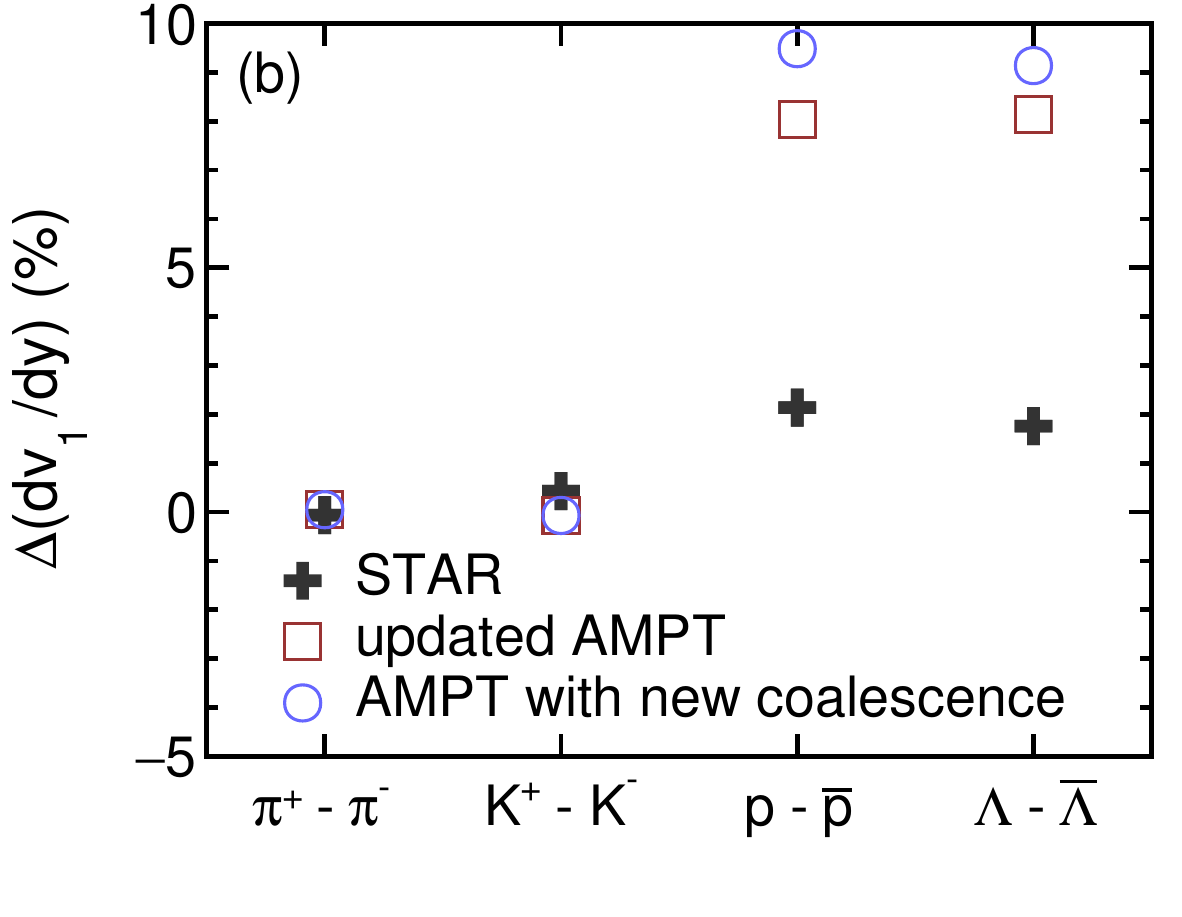}
  \end{minipage}
  \caption{(a) The slope $dv_1/dy$ for various particle species and (b) particle-antiparticle slope differences from two versions of AMPT, compared with STAR data.}
\label{fig:8}
\end{figure*}

\subsection{Reference-plane dependence and stage-by-stage evolution}

Figure~\ref{fig:1} shows $v_1(y)$ calculated with different reference planes. 
The results are shown at four evolution stages: the initial partonic stage, final partonic stage, initial hadronic stage, and final hadronic stage. This test is used to establish the sensitivity of the extracted $v_1$ to the reference planes before carrying out the identified-particle analysis. At the initial partonic stage, shown in Fig.~\ref{fig:1}(a), $v_1$ with respect to $\Psi_{\rm RP}$, $\Psi_{\rm PP}$, and $\Psi_{\rm SP}$ is close to zero over the full rapidity range. This indicates that the initially produced partons carry little sideward momentum anisotropy relative to the collision geometry. After partonic scatterings, the final-parton $v_1$ remains small, although a weak rapidity-odd trend appears. This suggests that the Zhang's Parton Cascade (ZPC) stage in AMPT does not directly generate a large single-parton $v_1$, but it can build space-momentum correlations that are later converted into hadronic flow.
It is notable that the hadronic-stage results in Figs.~\ref{fig:1}(c) and (d) exhibit a positive midrapidity slope, whereas the partonic-stage $v_1$ is much smaller. This change indicates that the final hadronic $v_1$ in AMPT is not simply inherited from the averaged single-parton $v_1$. Instead, this behavior suggests that the quark coalescence process converts the partonic phase-space correlations into hadronic momentum anisotropy in a nonlinear way. In the string-melting mode, hadrons are formed from constituent quarks, and the hadron momentum is determined by the momenta of the coalescing quarks. Therefore, even when the inclusive parton-level $v_1$ is small because of cancellations among different quark flavors, rapidities, or spatial regions, the local correlation between the quark position, longitudinal motion, and transverse momentum can generate a sizable hadronic $v_1$ after coalescence.

At $\sqrt{s_{NN}}=27$ GeV, baryon stopping and finite net-baryon density are expected to enhance the correlation between rapidity and transverse position. Such a tilted or dipole-like partonic configuration can be weakly visible in the inclusive parton $v_1$ but becomes amplified when quarks close in phase space are combined into hadrons. The positive slope observed with respect to the $\Psi_{\rm RP}$, $\Psi_{\rm PP}$, and $\Psi_{\rm SP}$ after coalescence suggests that, with the present sign convention, projectile-going and target-going matter acquire opposite sideward deflections consistent with the global spectator geometry. The subsequent ART hadronic cascade reduces the magnitude of $v_1$ but largely preserves its sign, indicating that hadronic rescatterings partially dilute the directed-flow signal rather than reverse it.

Figure~\ref{fig:2} compares the stage-by-stage evolution of inclusive charged-particle $v_1(y)$ for the two AMPT calculations. Figure~\ref{fig:2}(a) shows the result from updated AMPT, while Fig.~\ref{fig:2} (b) shows that from AMPT with new coalescence. In both calculations, the initial partonic-stage $v_1$ is close to zero, indicating that the initially produced partons carry little directed-flow signal before transport evolution. After the partonic cascade, a small rapidity-odd structure develops at the parton level, but its magnitude remains much smaller than that observed after hadronization.
A clear difference between the two calculations appears after coalescence. In updated AMPT, the initial hadronic stage shows a sizable rapidity-odd $v_1$ with a positive midrapidity slope, and the final hadronic stage preserves the same sign after hadronic rescattering, although with a reduced magnitude. This indicates that the directed-flow signal is largely built up during the parton-to-hadron conversion and is subsequently diluted by the hadronic cascade. In contrast, AMPT with new coalescence generates only a weak hadronic $v_1$ after coalescence, and the final hadronic-stage result remains small over the full rapidity range. Therefore, although both calculations use the same new coalescence prescription, the much stronger hadronic $v_1$ in updated AMPT reflects the combined influence of the updated initial-state nuclear ingredients and local nuclear scaling on the partonic phase-space correlations before hadronization.

Overall, Fig.~\ref{fig:2} shows that the final charged-particle $v_1$ is not determined solely by the magnitude of the inclusive partonic $v_1$. The updated AMPT calculation develops stronger partonic space-momentum correlations that are converted into a sizable hadronic $v_1$, whereas AMPT with new coalescence produces a much weaker final signal. This stage comparison therefore identifies the parton-to-hadron transition as the key point where the difference between the two AMPT calculations becomes most visible.

\subsection{Meson $v_1$}

Figure~\ref{fig:3} compares $v_1(y)$ of $\pi^+$ and $\pi^-$ from the two AMPT calculations with STAR data. The AMPT results are multiplied by a factor of 5 for visibility and for comparison with the STAR data. Thus, both calculations significantly underpredict the absolute magnitude of pion $v_1$.
For the updated AMPT, shown in Fig.~\ref{fig:3}(a), the scaled $v_1$ for $\pi^{\pm}$ reaches a magnitude comparable to the data, but its midrapidity slope has the opposite sign to the data. This indicates that the updated AMPT gives a pion slope opposite to the STAR data. In contrast, AMPT with new coalescence, shown in Fig.~\ref{fig:3}(b), gives a negative slope consistent with the data after the same scaling and provides a better qualitative description of the pion rapidity dependence.
In both the data and the calculations, the difference between $\pi^+$ and $\pi^-$ is small, suggesting that charge-dependent effects are not the dominant feature of $v_1$ for $\pi^{\pm}$ in this observable. Since the two AMPT versions use the same new coalescence prescription, the different slopes for $\pi^{\pm}$ mainly reflect the impact of the updated initial-state nuclear ingredients and local nuclear scaling in the updated AMPT on the partonic phase-space correlations before hadronization. The failure of the updated AMPT to reproduce the pion slope also shows that an improved description of bulk transverse dynamics does not necessarily imply a correct description of rapidity-odd meson $v_1$ at BES energies.

Figure~\ref{fig:4} compares $v_1(y)$ of $K^+$, $K^-$, and $K_S^0$ from the two AMPT calculations with STAR data. In the updated AMPT, shown in Fig.~\ref{fig:4}(a), the kaon $v_1$ is very small over the full rapidity range and remains close to zero, although its weak rapidity dependence has the same negative slope as observed in the data. This indicates that the updated AMPT qualitatively reproduces the sign of kaon $v_1$ but strongly underpredicts its magnitude.
The result from AMPT with new coalescence is shown in Fig.~\ref{fig:4}(b). In this case, the calculated $K^+$, $K^-$, and $K_S^0$ $v_1$ values are comparable in magnitude to the STAR measurements and follow the observed negative rapidity slope. The differences among the three kaon species are small in both the model and the data within the present uncertainties, suggesting that the dominant feature of kaon $v_1$ is common to the strange-meson sector rather than being strongly charge dependent.

The comparison shows that AMPT with new coalescence provides a better description of kaon $v_1$ than the updated AMPT. Since both calculations use the same coalescence prescription, the near-zero kaon $v_1$ in the updated AMPT likely reflects the impact of its updated initial-state nuclear ingredients and local nuclear scaling on the strange-quark phase-space correlations before hadronization. Together with the pion results, this suggests that the updated AMPT calculation tends to suppress or misrepresent the meson directed-flow signal at this energy.

\subsection{Baryon, hyperon, and net-particle $v_1$}

Figure~\ref{fig:5} compares $v_1(y)$ of $p$ and $\bar{p}$ from the two AMPT calculations with STAR data. 
Both model calculations qualitatively reproduce the negative antiproton slope, but they strongly overestimate its magnitude. For protons, both calculations predict a sizable positive midrapidity slope, which is not supported by the STAR data.
In the updated AMPT, shown in Fig.~\ref{fig:5}(a), the calculated proton $v_1$ increases with rapidity, while the antiproton $v_1$ decreases rapidly. This produces a large particle-antiparticle splitting. The antiproton trend has the correct sign relative to the data, but its magnitude is too large, whereas the proton slope has the wrong sign or is too positive compared with the weak STAR proton signal. The result indicates that the updated AMPT does not properly balance the directed motion of transported protons and pair-produced baryons at $\sqrt{s_{NN}}=27$ GeV.
The AMPT with new coalescence result in Fig.~\ref{fig:5}(b) shows a similar results. The proton $v_1$ remains positive and too large, and the antiproton $v_1$ exhibits an even stronger negative slope than the data. Thus, neither calculation gives a satisfactory simultaneous description of proton and antiproton $v_1$. Compared with AMPT with new coalescence, the updated AMPT slightly reduces the magnitude of the antiproton $v_1$, but the discrepancy with STAR remains significant.
The large model splitting between $p$ and $\bar{p}$ suggests that the baryon is more sensitive than the meson to the treatment of baryon transport, partonic space-momentum correlations, and hadronic rescattering at this energy. Since the two versions use the same coalescence prescription, the differences between the two calculations should be associated with the updated initial-state ingredients and local nuclear scaling in the updated AMPT rather than with a change in hadronization. The failure to reproduce the weak proton slope indicates that additional constraints on baryon stopping and late-stage baryonic interactions are needed for a reliable description of baryon $v_1$.

Figure~\ref{fig:6} shows $v_1(y)$ of $\Lambda$ and $\bar{\Lambda}$ from the two AMPT calculations compared with STAR data. 
Both AMPT calculations qualitatively reproduce the negative slope of $\bar{\Lambda}$, but they significantly overestimate its magnitude. For $\Lambda$, both calculations predict a sizable positive slope, which is much larger than the weak slope observed in the data.
In the updated AMPT, shown in Fig.~\ref{fig:6}(a), the calculated $v_1$ for $\Lambda$ increases with rapidity, whereas $v_1$ for $\bar{\Lambda}$ decreases strongly. This leads to a large $\Lambda$--$\bar{\Lambda}$ splitting that is not supported by the STAR data. The result from AMPT with new coalescence, shown in Fig.~\ref{fig:6}(b), exhibits a similar behavior, with an even stronger negative $\bar{\Lambda}$ slope. Thus, as in the proton, neither calculation provides a simultaneous description of hyperon and antihyperon $v_1$.
The similarity between the proton and $\Lambda$ results suggests that the main deficiency is related to the modeling of baryon and antibaryon directed motion rather than to a purely strange-quark effect. Since $\Lambda$ carries both baryon number and strangeness, its $v_1$ is sensitive to baryon transport, strange-quark phase-space correlations, and hyperon rescattering in the hadronic phase. The overpredicted $\Lambda$--$\bar{\Lambda}$ splitting indicates that the current AMPT descriptions may generate too strong a separation between transported-baryon and pair-produced antibaryon components at $\sqrt{s_{NN}}=27$ GeV. The slightly smaller magnitude in the updated AMPT relative to AMPT with new coalescence suggests that the updated initial-state ingredients and local nuclear scaling reduce, but do not remove, this discrepancy.

Figure~\ref{fig:7} shows $v_1(y)$ obtained from the standard yield-weighted decomposition for net-$p$ and net-$\Lambda$. Figure~\ref{fig:7}(a) presents the updated AMPT result, while Fig.~\ref{fig:7}(b) shows AMPT with new coalescence. In both calculations, net-$p$ and net-$\Lambda$ exhibit a clear rapidity-odd structure with a positive midrapidity slope. The two net-particle species are very close to each other over the full rapidity range, with net-$\Lambda$ showing only a slightly larger magnitude than net-$p$.
The positive slopes indicate that the constructed net-baryon $v_1$ is dominated by the transported-baryon component in the model. This is expected at $\sqrt{s_{NN}}=27$ GeV, where baryon stopping is sizable and the net-baryon density around midrapidity is non-negligible. The similarity between net-$p$ and net-$\Lambda$ suggests that the dominant contribution to the net-particle $v_1$ is associated with baryon-number transport rather than with a strong additional strangeness-dependent effect.
The comparison between Figs.~\ref{fig:7} (a) and (b) shows that the net-particle $v_1$ is only weakly modified by the updated AMPT. The updated AMPT gives a slightly smaller magnitude than AMPT with new coalescence, but the overall shape and positive slope are essentially unchanged. This indicates that, although the updated initial-state nuclear ingredients and local nuclear scaling affect the meson and antibaryon sectors more visibly, the constructed net-baryon $v_1$ remains largely controlled by the transported-baryon dynamics already present in both calculations.

\subsection{Midrapidity slopes and particle-antiparticle splitting}
\label{sec:slope_difference}

Figure~\ref{fig:8}(a) summarizes the midrapidity slopes $dv_1/dy$ for the identified particles and net-particle observables discussed above. This comparison provides a compact view of the model performance. For pions, the STAR data show negative slopes for both $\pi^+$ and $\pi^-$, while the updated AMPT gives slopes close to zero or slightly positive, consistent with the opposite rapidity trend observed in Fig.~\ref{fig:3}(a). AMPT with new coalescence gives negative pion slopes and therefore reproduces the sign of the data more successfully. For kaons, the updated AMPT gives slopes close to zero, indicating a strong suppression of kaon $v_1$, whereas AMPT with new coalescence gives negative slopes comparable to the STAR measurements. Thus, AMPT with new coalescence provides a better overall description of the measured $dv_1/dy$ for mesons.
The situation is different for the baryons. Both AMPT calculations predict large positive slopes for $p$ and $\Lambda$, while the STAR slopes are much smaller. For $\bar{p}$ and $\bar{\Lambda}$, both calculations give large negative slopes, substantially larger in magnitude than the data. As a result, the models overpredict the separation between baryons and antibaryons. The net-$p$ and net-$\Lambda$ slopes are also positive in both calculations and are significantly larger than the STAR values, indicating that the transported-baryon $v_1$ generated in the models is too strong at $\sqrt{s_{NN}}=27$ GeV.

Figure~\ref{fig:8}(b) shows the particle-antiparticle slope differences, defined as $\Delta (dv_1/dy)=(dv_1/dy)_{\rm particle}-(dv_1/dy)_{\rm antiparticle}$. For the mesons, both the STAR data and the model calculations show small differences, indicating that charge-dependent splitting is weak in the light- and strange-meson sectors. In contrast, the baryon-antibaryon splittings are strongly overestimated by both AMPT calculations. The calculated $\Delta (dv_1/dy)_p$ and $\Delta (dv_1/dy)_\Lambda$ are several times larger than the STAR values, with AMPT with new coalescence giving the largest splittings.

The slope comparison demonstrates that the main model tension at $\sqrt{s_{NN}}=27$ GeV lies in the baryon and antibaryon. Although AMPT with new coalescence describes the meson slopes, especially kaons, better than the updated AMPT, neither calculation can simultaneously reproduce the weak $p$ and $\Lambda$ slopes, the moderate antibaryon slopes, and the measured baryon-antibaryon splitting. Since the two versions use the same new coalescence prescription, these differences should be associated with the combined effects of the updated initial-state nuclear ingredients and local nuclear scaling in updated AMPT, together with the common limitations of the AMPT treatment of baryon stopping, antibaryon production, and hadronic baryon interactions. The large overprediction of $\Delta (dv_1/dy)_p$ and $\Delta (dv_1/dy)_\Lambda$ suggests that additional constraints on baryon transport and late-stage hadronic dynamics are required for a quantitative description of $v_1$ at BES energies.

\section{Summary}
\label{sec:summary}

We have studied identified-hadron directed flow in Au+Au collisions at $\sqrt{s_{NN}}=27$ GeV using two string-melting AMPT calculations. The updated AMPT calculation includes modern initial-state nuclear ingredients and local nuclear scaling, while AMPT with new coalescence uses the same new quark coalescence prescription but does not include these additional updates. Because the hadronization prescription is common to both calculations, their comparison tests the combined effect of the updated AMPT ingredients on $v_1$ without introducing a change of the coalescence algorithm.

The event-plane and stage-by-stage analyses show that the partonic-stage $v_1$ is small, whereas a sizable hadronic directed flow develops after coalescence and is partially reduced by hadronic rescattering. The consistency among the reaction-plane, participant-plane, and spectator-plane results at the hadronic stages supports the use of the spectator plane for the identified-particle analysis. These results indicate that the final directed flow is strongly affected by the conversion of partonic phase-space correlations into hadrons and by subsequent hadronic interactions. The comparison with STAR data shows a clear difference between the meson and baryon sectors. AMPT with new coalescence gives a better qualitative description of the pion and kaon slopes, while the updated AMPT suppresses the kaon signal and gives a pion slope opposite to the data. For $p$, $\bar{p}$, $\Lambda$, and $\bar{\Lambda}$, however, both calculations fail to reproduce the data quantitatively. In particular, they overpredict the baryon--antibaryon slope splittings and generate too large positive slopes for constructed net $p$ and net $\Lambda$'s, indicating an overly strong transported-baryon directed flow.

The present results demonstrate that identified-hadron $v_1$, especially $\Delta (dv_1/dy)$ and net-baryon directed flow, provides a stringent constraint on baryon transport and finite-baryon-density dynamics in AMPT. The main model deficiency at $\sqrt{s_{NN}}=27$ GeV is the excessive baryon--antibaryon splitting, which points to the need for improved descriptions of baryon stopping, antibaryon dynamics, and hadronic baryon interactions. Future work should include switch-off calculations of the updated PDFs, position-dependent nuclear shadowing, and local nuclear scaling, as well as flavor-resolved quark $v_1$, hadronic rescattering studies, and systematic centrality and beam-energy scans.

\begin{acknowledgments}
We would like to thank Zi-Wei Lin, Chao Zhang, Liang Zheng, and Yun-Cun He for their important contributions to the development and improvement of the AMPT model, which made it possible for us to carry out this study. We are also grateful to Ke Yang for providing the computational resources that enabled the numerical simulations presented in this work. We further thank Di-Yu Shen for valuable discussions. This work is supported by the National Natural Science Foundation of China under Grant No.~12105054.

\end{acknowledgments}

	\bibliography{refs}

\end{document}